\documentclass[aps,prd,reprint,longbibliography, nofootinbib,superscriptaddress,floatfix]{revtex4-2}

\usepackage[T1]{fontenc}
\usepackage[dvipsnames]{xcolor}
\usepackage[english]{babel}
\usepackage{graphicx,color,overpic,mathtools}
\usepackage{amsthm,amsmath,amssymb,mathrsfs}
\definecolor{myred}{RGB}{179, 27, 27}
\definecolor{teal}{RGB}{0, 128, 128}
\definecolor{myblue}{RGB}{71, 81, 200}
\usepackage{hyperref}
\hypersetup{
	colorlinks=true,
	linkcolor=teal, 
	citecolor=teal, 
	urlcolor=teal  
}

\newcommand{\MBH}{M_{\mathrm{BH}}}
\newcommand{\Mh}{M_{\mathrm{halo}}}
\newcommand{\comp}{\mathcal C}
\newcommand{\wA}{\hat\omega_{\mathrm A}}
\newcommand{\wP}{\hat\omega_{\mathrm P}}
\newcommand{\wK}{\hat\omega_{\mathrm K}}
\newcommand{\wref}{\hat\omega_{\mathrm{ref}}}
\newcommand{\dpar}{\Delta\hat\omega_{\mathrm{PA}}}

\begin{document}
\title{Gravitational ringdown of slowly rotating black holes in matter halos: \\Fluid response, redshift and parity splitting}
\author{Kyriakos Destounis}
\affiliation{CENTRA, Departamento de F\'{i}sica, Instituto Superior T\'{e}cnico -- IST, Universidade de Lisboa -- UL, Avenida Rovisco Pais 1, 1049-001 Lisboa, Portugal}
\affiliation{School of Applied Mathematical and Physical Sciences -- SEMFE, Physics Department, National Technical University of Athens, Polytechnic Campus, Zografou 15772, Athens, Greece}

\begin{abstract}
Two families of gravitational ringdown modes have identical oscillation frequencies and damping rates in vacuum Kerr. We follow the corresponding fundamental quadrupole modes for slowly rotating black holes in two dark matter halos, a Hernquist cusp and a Dehnen core. We perturb the metric and halo together through fourth order in spin. The redshift of the spherical halo predicts the shift shared by both modes when it rescales both the Kerr frequency and the spin. A smaller difference between the modes survives. For compact halos ten times the black hole mass, increasing the spin from zero to $0.25$ widens the splitting in Hernquist and narrows it in cored Dehnen. Lowering the radial sound speed at fixed geometry changes mainly the polar-led mode in both halos. The separation between two modes that coincide in vacuum thus carries information about how the surrounding matter responds to a gravitational perturbation.
\end{abstract}
\maketitle

\textit{Introduction.} The mass and spin of a Kerr black hole (BH) determine the frequencies and damping rates of its quasinormal modes (QNMs) \cite{Kokkotas:1999bd,Berti:2009kk,Konoplya:2011qq}. We can test this prediction by measuring the gravitational waves (GWs) emitted as a perturbed BH rings down. \cite{Berti:2025hly,AbacGW250114Spectroscopy2026,Destounis:2023ruj}. The branches that reduce to axial (odd-parity) and polar (even-parity) modes at zero spin also share the same complex frequency in vacuum Kerr \cite{Teukolsky1973,Leaver1985,Franchini2023}. Higher-curvature corrections can break this isospectrality \cite{CanoHigherDerivative2022}, and GW observations already constrain parity splitting \cite{Chung2026}. Interpreting such a test requires knowing how much splitting surrounding matter can produce within general relativity.

Stellar motions and gas rotation curves in dwarf galaxies give inner dark matter densities consistent with cusps in some systems and cores in others \cite{ReadDwarfs2019}. A growing central BH can redistribute either profile, leaving the density in the strong-field region uncertain \cite{Sadeghian2013}. The Hernquist and cored Dehnen profiles model these possibilities \cite{Hernquist1990,Dehnen1993}. Both Newtonian densities fall as $r^{-4}$ at large radii, with an $r^{-1}$ central cusp for Hernquist and a finite-density core for Dehnen. In the spherical Hernquist model, the halo changes light deflection~\cite{Kouniatalis:2025itj} and redshifts orbital frequencies~\cite{Destounis:2022obl}.

Exterior matter can shift even the fundamental QNM \cite{LeungDirty1997,Cardoso2022,Pezzella2025,CheungElephant2022}. The ringdown waveform can nevertheless remain close to vacuum \cite{RosatoGraybody2024}, and a common redshift can mimic a change in the inferred Kerr mass and spin \cite{Spieksma2025}. Matter can also respond to the perturbation. In spherical halos, polar perturbations drive fluid motion that can contribute to radiation from an extreme-mass-ratio binary \cite{CardosoHaloEMRI2022,Speeney2024} or to the ringdown \cite{Liang:2026uut}. A dynamical thin shell can add polar resonances \cite{Laeuger2025}, and a spherical Hernquist halo already splits the gravitational branches in a way that depends on the sound speed \cite{DestounisPezzella2026}.

For slowly rotating BHs, axial equations are available at first order in spin for anisotropic matter. A local Kerr estimate captures much of the axial shift in a Hernquist halo with a vacuum cavity \cite{FengPengAxial2024,FengWang2026}. A recent study relates the dilute shift of test-scalar QNMs in rotating Hernquist-like and smoothly truncated Navarro--Frenk--White halos to their central potential. Rescaling the Kerr frequency and spin captures most of the scalar shift \cite{Destounis:2026ueu}. The gravitational problem also probes the response of the halo.

We follow the axial-led and polar-led $(\ell,m,n)=(2,2,0)$ modes through fourth order in spin on the rotating Hernquist equilibria of Ref.~\cite{Fernandes2025} and their cored Dehnen extension. To our knowledge, this is the first calculation to track both fundamental gravitational branches of a slowly rotating BH while allowing the matter in a cusped or cored dark matter halo to respond. For compact halos ten times the BH mass, increasing the spin from zero to $0.25$ widens the splitting in Hernquist and narrows it in cored Dehnen. Changing the sound speed at fixed geometry moves mainly the polar-led mode. The two branches share a geometric redshift, beyond which their separation contains an imprint of how the halo responds.

\begin{figure*}[!t]
 \centering
 \includegraphics[width=\linewidth]{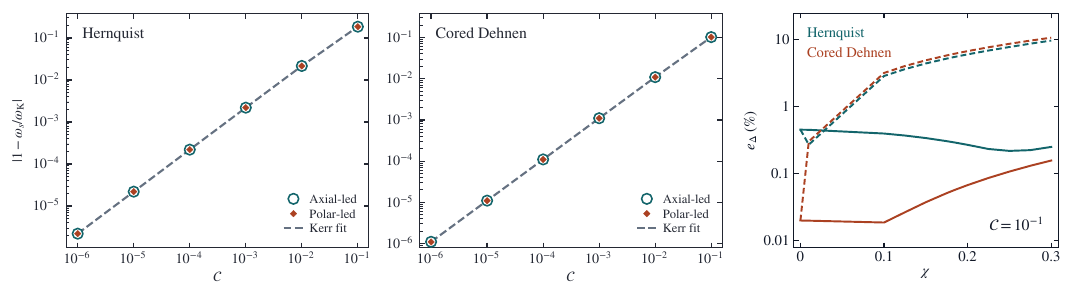}
 \caption{The left and center panels show the magnitude of the fractional shift from Kerr versus compactness at $\chi=0.25$ and $\Mh/\MBH=10$. Axial-led and polar-led markers nearly coincide. Dashed curves give the rotating-horizon prediction, Eq.~\eqref{eq:reference}. At $\comp=10^{-1}$ the right panel shows the error as a percentage of the halo-induced shift, taking the maximum over both branches and $\Mh/\MBH=10,10^3$ at each spin. Both predictions use the spherical redshift, with Kerr spin $\chi$ (dashed) or $z_0^2\chi$ (solid). All panels use $c_r=0.9$, $c_t=0$, and fourth-order Kerr frequencies.}
 \label{fig:redshift}
\end{figure*}

\textit{Einstein--fluid perturbations.} We work in quasi-isotropic coordinates with $G=c=1$ and normalize time at infinity. The horizon Smarr mass and the halo mass are
\begin{equation}
 \MBH=\frac{\kappa_H A_H}{4\pi}+2\Omega_H J,
 \qquad \Mh=M_{\mathrm{ADM}}-\MBH,
 \label{eq:masses}
\end{equation}
where $A_H$, $\kappa_H$, $\Omega_H$, and $J$ are the horizon area, surface gravity, angular velocity, and angular momentum \cite{Fernandes2025}. We use $\chi=J/\MBH^2$, $\comp=\Mh/a_0$, and $\hat\omega=\MBH\omega$, where $a_0$ is the halo scale. We set $\MBH=1$ in the numerical calculation.

We model the halo as an anisotropic fluid. In equilibrium it has zero radial pressure and moves with the locally non-rotating observers normal to the constant-time slices. Let $u^\mu$ be the four-velocity and $k^\mu$ and $\eta^\mu$ be unit radial and azimuthal vectors in the fluid rest frame. The stress tensor is
\begin{align}
 T_{\mu\nu}={}&(\rho+p_\theta)u_\mu u_\nu+p_\theta g_{\mu\nu}
   +(p_r-p_\theta)k_\mu k_\nu \nonumber\\
 &+(p_\phi-p_\theta)\eta_\mu\eta_\nu .
 \label{eq:stress}
\end{align}
We perturb the metric, density, and velocity together. We obtain the perturbed radial and azimuthal directions by projecting $dr$ and $d\phi$ with the perturbed metric and velocity. To specify the response of the halo, we relate its pressure and density perturbations by $\delta p_r=c_r^2\delta\rho$ and $\delta p_\theta=\delta p_\phi=c_t^2\delta\rho$. These are Eulerian relations in Regge--Wheeler gauge. We use the same prescription for both profiles and set the tangential sound speed $c_t$ to zero.

We solve $\delta G_{\mu\nu}=8\pi\delta T_{\mu\nu}$ together with the linearized conservation law. In mixed components, conservation reads
\begin{equation}
 \nabla_\mu\delta T^\mu{}_{\nu}
   +\delta\Gamma^\mu_{\mu\lambda}T^\lambda{}_{\nu}
   -\delta\Gamma^\lambda_{\mu\nu}T^\mu{}_{\lambda}=0 .
 \label{eq:conserve}
\end{equation}
The Supplemental Material gives the perturbed tensors and their harmonic projection. With time and azimuthal dependence $e^{-i\omega t+im\phi}$, we impose the spherical Regge--Wheeler gauge at each order in spin \cite{ReggeWheeler1957,Zerilli1970,Franchini2023}. Within each reflection sector we retain the $\ell=2,3,4$ couplings that contribute to the quadrupole frequency through fourth order \cite{Pani2012,Franchini2023}. Rotation couples the axial-led quadrupole to polar $\ell=3$ perturbations at first order. These can feed back on its frequency at second order, so a dependence on $c_r$ is possible even for the axial-led mode beyond linear order in spin.

\begin{figure*}[!t]
 \centering
 \includegraphics[width=0.95\linewidth]{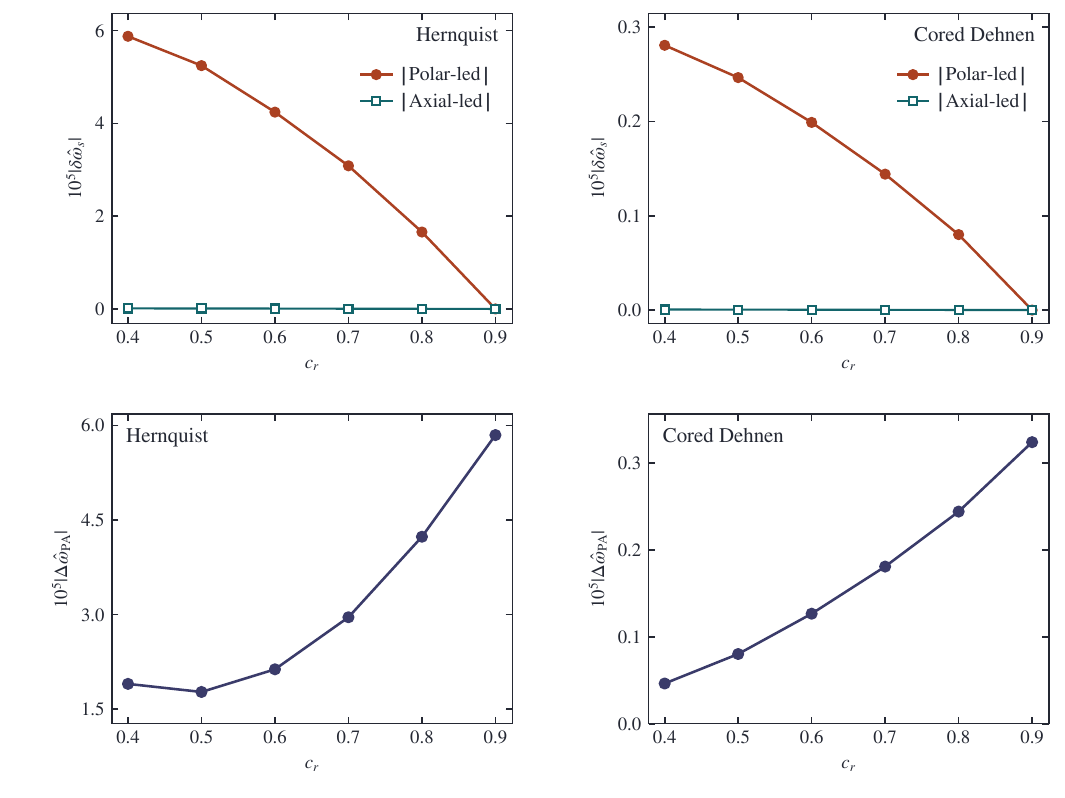}
 \caption{Response to radial sound speed at fixed geometry for $\chi=0.25$, $\Mh/\MBH=10$, $\comp=10^{-1}$, and $c_t=0$. The top panels show each frequency's displacement, $|\delta\hat\omega_s|=|\hat\omega_s(c_r)-\hat\omega_s(0.9)|$. The bottom panels show the separation $|\dpar|$ between branches. Vertical scales differ between profiles.}
 \label{fig:sound}
\end{figure*}

We use two-sided shooting for both gravitational and acoustic waves, propagating ingoing solutions outward from the horizon and outgoing solutions inward along a complex radial contour. At the horizon, $\omega-m\Omega_H$ and $\kappa_H$ set the gravitational phase and the fluid equations determine the acoustic phase. At infinity the leading wave numbers are $\omega$ and $\omega/c_r$, respectively. A common nonzero solution at the matching radius gives $F(\omega,\chi)=0$. We expand this condition through fourth order in spin and fix its first two frequency coefficients with independent spherical and linear-spin calculations. We vary the radial grid and contour and check the vacuum limit against the continued-fraction Kerr spectrum \cite{Leaver1985}.

\textit{Common redshift.} At $\chi=0.25$ and $\Mh/\MBH=10$, we vary $\comp$ from $10^{-6}$ to $10^{-1}$ for both profiles. The two branches shift together on the scale of Fig.~\ref{fig:redshift}. We match Kerr to each halo spacetime's horizon area and angular momentum to estimate the geometric shift. Defining $M_{\mathrm{irr}}^2=A_H/(16\pi)$ gives $M_L^2=M_{\mathrm{irr}}^2+J^2/(4M_{\mathrm{irr}}^2)$ and $\chi_L=J/M_L^2$ for this Kerr BH. Its surface gravity $\kappa_L$ and angular velocity $\Omega_L$ give the time redshift $z=\kappa_H/\kappa_L$ and the angular velocity shift $\Omega_e=\Omega_H-z\Omega_L$. The dimensionless reference frequency is
\begin{equation}
 \wref=\frac{z\MBH}{M_L}\,\wK(\chi_L)+m\MBH\Omega_e,
 \label{eq:reference}
\end{equation}
where $\wK(\chi_L)=M_L\omega_{\mathrm K}(\chi_L)$. This prediction follows both branches across the six sampled compactnesses. In the most dilute cored Dehnen model the halo shift is small enough that the polar-led result has appreciable numerical uncertainty (Sec.~\ref{sec:supp_redshift_approximants}).

\begin{figure*}[!t]
 \centering
 \includegraphics[width=0.95\linewidth]{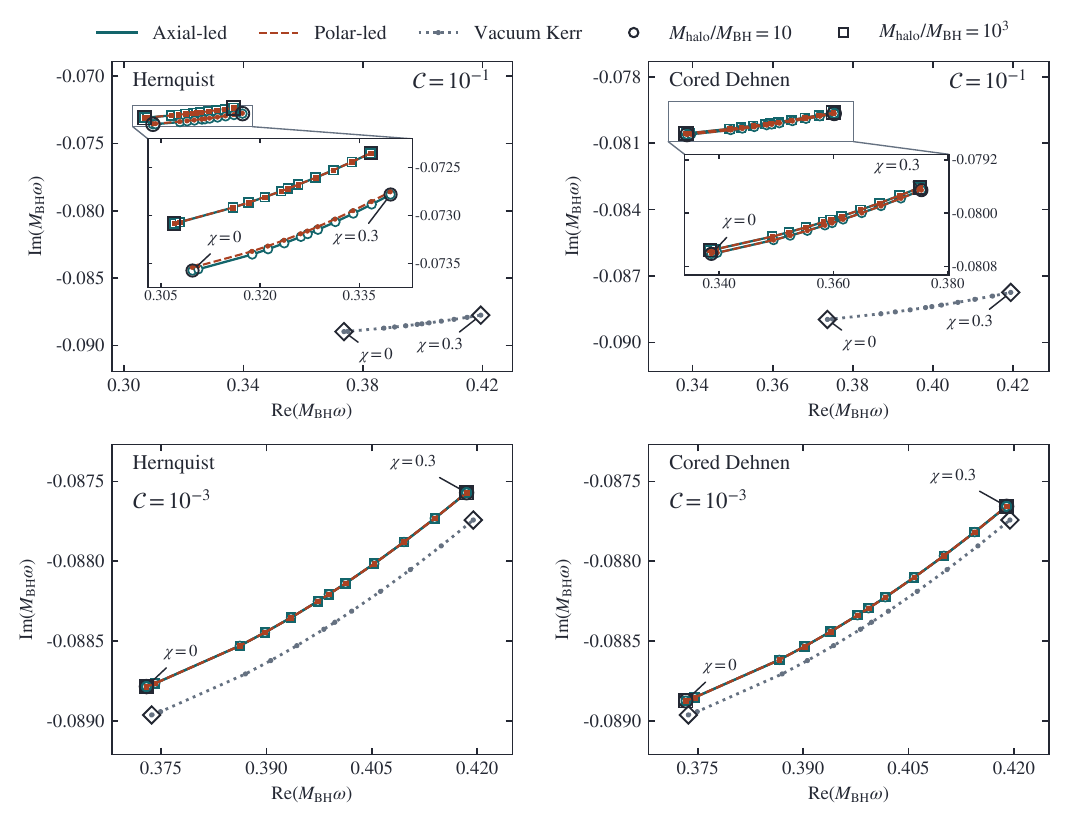}
 \caption{Fundamental gravitational frequencies in the complex plane for $0\leq\chi\leq0.30$. Columns compare Hernquist and cored Dehnen, and rows compare $\comp=10^{-1}$ and $10^{-3}$. All panels use $c_r=0.9$, $c_t=0$, and the same fourth-order Kerr curve. Insets enlarge the compact halo tracks. Circles and squares denote $\Mh/\MBH=10$ and $10^3$, respectively. Larger markers identify the endpoints.}
 \label{fig:spin}
\end{figure*}

The two Smarr relations give $\MBH=zM_L+2\Omega_e J$. In the dilute limit at fixed halo mass, the halo potential gives $z=1-\comp/(2-\gamma)+o(\comp)$ and the angular shift is subleading. At fixed $\chi$, the frequency ratio is $\hat\omega/\wK(\chi)=1-c_{\mathrm K}\comp+o(\comp)$ with
\begin{equation}
 c_{\mathrm K}=\frac{2}{2-\gamma}\left[
  1+\chi\,\frac{\partial_\chi\wK(\chi)}{\wK(\chi)}
 \right].
 \label{eq:redshift_slope}
\end{equation}
Here $\gamma=1$ for the Hernquist cusp and $0$ for the Dehnen core. At the same small compactness the central potential is twice as deep in the cusp, so Eq.~\eqref{eq:redshift_slope} predicts twice the leading fractional shift. One factor of $z$ rescales time and a second converts from the local Kerr mass to $\MBH$. The latter also changes the spin of the Kerr comparison to $\chi_L\simeq z^2\chi$. At $\chi=0.25$, the slopes fitted at $\comp\leq10^{-4}$ reproduce the predicted factor of two. The difference between the two branches' slopes is smaller than the variation under radial refinement (Sec.~\ref{sec:supp_redshift_approximants}).

The right panel of Fig.~\ref{fig:redshift} compares $z_0^2\wK(\chi)$ and $z_0^2\wK(z_0^2\chi)$ using the spherical horizon redshift $z_0$ at the same $\MBH$, $\Mh$, and $a_0$. For each branch $s$, $e_\Delta=|\hat\omega_{\rm app}-\hat\omega_s|/|\hat\omega_s-\wK(\chi)|$ measures the prediction error relative to the halo-induced shift. The predictions coincide at zero spin. As spin increases, rescaling the Kerr spin improves the prediction. With the spin rescaled, the error stays below $0.5\%$ of the complex shift from Kerr in both compact profiles at all sampled spins up to $\chi=0.30$ (Sec.~\ref{sec:supp_redshift_approximants}).

\textit{Axial--polar splitting.} Subtracting the two complex frequencies, $\dpar=\wP-\wA$, removes any shift common to them. Its real part gives the difference in oscillation frequency. A positive imaginary part of $\dpar$ means that the polar-led mode decays more slowly under our $e^{-i\omega t}$ convention. To test whether we resolve the splitting, we recompute it at fixed physical parameters with different radial grids, near-horizon starting points, and exterior contours. For two such settings $a$ and $b$, we compare $|\dpar^{(a)}-\dpar^{(b)}|$ with the magnitude of the splitting. We also check the change from third to fourth order in spin (Table~\ref{tab:supp_split_resolution}).

At $\comp=10^{-1}$, $\chi=0.25$, $\Mh/\MBH=10$, and $c_r=0.9$, we obtain
\begin{align}
 \dpar^{\mathrm{H}}&=(-5.05+2.94i)\times10^{-5},\nonumber\\
 \dpar^{\mathrm{D}}&=(-3.15-0.724i)\times10^{-6},
 \label{eq:compact_split}
\end{align}
where H and D denote Hernquist and cored Dehnen, respectively. Both splittings exceed the changes under radial refinement and the change from third to fourth order in spin. In both halos the polar-led mode oscillates more slowly than the axial-led mode. It also damps more slowly in Hernquist, but more rapidly in cored Dehnen. At $\comp=10^{-2}$ the Hernquist splitting is still larger than both numerical checks. At $\comp=10^{-3}$ its magnitude, $5.52\times10^{-9}$, is comparable to the radial variation bound, $5.20\times10^{-9}$. For cored Dehnen the splittings at all sampled $\comp\leq10^{-2}$ lie below the corresponding bounds.

From $\chi=0$ to $0.25$, the complex change $\dpar(0.25)-\dpar(0)$ is $(-4.69-4.21i)\times10^{-6}$ for Hernquist and $(7.77-2.56i)\times10^{-7}$ for cored Dehnen. Both the oscillation-frequency gap and the magnitude of the complex splitting grow in the cusp and shrink in the core. A separate radial solver, applied through fifth order in spin, gives $(7.81-2.61i)\times10^{-7}$ for the Dehnen change, supporting the decrease (Sec.~\ref{sec:supp_independent_dehnen}).

To match the Hernquist redshift, we reduce the Dehnen scale to $a_0/\MBH=51.4874$ while keeping the masses and spin fixed. The Dehnen splitting then grows to $2.02\times10^{-5}$, still about a third of the Hernquist value. Matching the horizon time redshift alone therefore does not fix the splitting.

\textit{Fluid response at fixed geometry.} Varying $c_r$ changes the radial pressure response at fixed equilibrium and Kerr reference. The upper panels of Fig.~\ref{fig:sound} show $|\delta\hat\omega_s|$, where $\delta\hat\omega_s=\hat\omega_s(c_r)-\hat\omega_s(0.9)$ for each branch $s$. Lowering $c_r$ from $0.9$ to $0.4$ raises the polar-led oscillation frequency in both halos. The axial-led response is much smaller in Hernquist and lies within the radial numerical variation in cored Dehnen. At $c_r=0.4$ the separation (lower panels) is about one third of its $c_r=0.9$ value in Hernquist and one seventh in cored Dehnen. As $c_r$ falls, the Dehnen separation decreases throughout the scan. In Hernquist the smallest sampled separation occurs at $c_r=0.5$.

Because the geometry is held fixed, this change in splitting measures the effect of the perturbed halo pressure. The splitting at a single sound speed also depends on how waves propagate in the equilibrium spacetime. Separating those contributions in absolute terms requires another model for the perturbed stress tensor. Even in spherical symmetry, different prescriptions for the matter response can affect the axial spectrum \cite{ZhaoPani2026}.

\textit{Spin dependence.} Figure~\ref{fig:spin} compares eight spin sequences. As spin increases, the fundamental modes oscillate faster and decay more slowly in both halos. At $\comp=10^{-1}$ each halo curve lies at lower oscillation frequency and weaker damping than Kerr at the same spin. This displacement is larger for Hernquist than for cored Dehnen. At $\comp=10^{-3}$ the curves approach Kerr, and within each profile the two halo masses nearly coincide even after subtracting Kerr and dividing by $\comp$ (Fig.~\ref{fig:spin_shift}). The common shift dominates these tracks. Table~\ref{tab:supp_split_resolution} shows where the smaller parity splitting is resolved.

\textit{Conclusions.} The fundamental gravitational modes of a slowly rotating BH in a halo retain two kinds of information about the surrounding matter. Most of the frequency shift follows from the equilibrium geometry. Even the redshift of the spherical halo predicts this common shift accurately when it rescales both the Kerr frequency and the spin. Comparing the axial-led and polar-led modes on the same rotating background reveals a smaller effect. In the compact halos ten times the BH mass, spin widens the separation in the Hernquist cusp and narrows it in the Dehnen core. For the cored halo with $\Mh/\MBH=10^3$, the splitting at $\chi=0.25$ lies below our numerical resolution. On a fixed equilibrium, changing the radial sound speed moves mainly the polar-led mode. This identifies a contribution from the halo's pressure response that cannot be inferred from the equilibrium density profile alone.

For black hole spectroscopy, these results give an example within general relativity in which a common redshift mimics a change of Kerr parameters while the two branches remain distinct. The two halo profiles connect this question to galactic dynamics, where stars and gas constrain the equilibrium mass distribution. A ringdown calculation asks a complementary question about how that matter responds on the timescale of a BH oscillation. A kinetic treatment of collisionless dark matter would test how much of the fluid result survives a different description of the halo.

Extending this calculation to rapid rotation requires solving the coupled perturbation equations on axisymmetric equilibria without expanding in spin. The frequencies obtained here would provide a benchmark in their common range of validity. Calculating how strongly a merger excites each branch and fitting the resulting waveforms at realistic signal-to-noise ratios would test whether the splitting is measurable. 

\textit{Acknowledgments.} K.D. acknowledges financial support provided by FCT--Funda\c{c}\~ao para a Ci\^encia e a Tecnologia, I.P., under the Scientific Employment Stimulus -- Individual Call -- Grant No.~2023.07417.CEECIND/CP2830/CT0008. K.D. would also like to thank the Funda\c{c}\~ao para a Ci\^encia e Tecnologia (FCT), Portugal, for the financial support to the Center for Astrophysics and Gravitation (CENTRA/IST/ULisboa) through grant No.~UID/PRR/00099/2025 and grant No.~UID/00099/2025. This project has received funding from the European Union's Horizon MSCA-2022 research and innovation programme ``Einstein Waves'' under grant agreement No.~101131233.

\textit{Data availability.} The Supplemental Material gives the model parameters and convergence tests. The accompanying CSV gives the complex poles of the compactness and sound-speed scans and the values recovered from the spin plots.

\bibliography{references}

\onecolumngrid
\setcounter{secnumdepth}{2}
\setcounter{section}{0}
\setcounter{equation}{0}
\setcounter{figure}{0}
\setcounter{table}{0}
\renewcommand{\thesection}{S\Roman{section}}
\renewcommand{\theequation}{S\arabic{equation}}
\renewcommand{\thefigure}{S\arabic{figure}}
\renewcommand{\thetable}{S\arabic{table}}
\renewcommand{\theHsection}{supp.\arabic{section}}
\renewcommand{\theHequation}{supp.\arabic{equation}}
\renewcommand{\theHfigure}{supp.\arabic{figure}}
\renewcommand{\theHtable}{supp.\arabic{table}}

\pdfbookmark[0]{Supplemental Material}{suppl}
\begin{center}
{\large\bfseries Supplemental Material\par}
\end{center}

\section{Equilibria and perturbation equations}
\label{sec:sm:perturbations}

\subsection{Stationary backgrounds}

We use the stationary metric of Ref.~\cite{Fernandes2025} in quasi-isotropic coordinates, with time normalized at infinity and $N_\pm=1\pm r_H/r$. The line element is
\begin{equation}
\begin{split}
 ds^2&=-A\,dt^2+B(dr^2+r^2d\theta^2)+C(d\phi-\varpi\,dt)^2,\\
 A&=f(N_-/N_+)^2,\quad B=(gh/f)N_+^4,\quad C=(g/f)N_+^4r^2\sin^2\theta.
\end{split}
\label{eq:sm:background}
\end{equation}
Here $r_H$ is the horizon radius and $f,g,h,\varpi$ are metric functions. The fluid has $u^\mu=A^{-1/2}(1,0,0,\varpi)$, $p_r=0$, and rest-frame density
\begin{equation}
 \rho_\gamma(r)=\frac{(3-\gamma)\mathcal M(a_0+r_H)}
 {4\pi r^\gamma(r+a_0)^{4-\gamma}b_\gamma(r)^5}
 \left(1-\frac{r_H}{r}\right)^2,
 \label{eq:sm:density}
\end{equation}
where $\gamma=1$ for Hernquist and $\gamma=0$ for cored Dehnen~\cite{Fernandes2025,Dehnen1993}. In either spherical seed, the spatial metric is $b_\gamma^4(dr^2+r^2d\Omega^2)$. Define $F_\gamma=b_\gamma^5\rho_\gamma$, $I_\gamma(r)=\int_{r_H}^r s^2F_\gamma(s)\,ds$, and $U_\gamma(r)=\int_r^\infty sF_\gamma(s)\,ds$. The Hamiltonian constraint $(r^2b_\gamma')'=-2\pi r^2F_\gamma$ with $b_\gamma(\infty)=1$ and $(rb_\gamma^2)'(r_H)=0$ gives
\begin{equation}
 b_\gamma=1+\frac{r_H}{r}+2\pi\left[\frac{I_\gamma(r)}{r}
                 +U_\gamma(r)+\frac{r_H}{r}U_\gamma(r_H)\right].
 \label{eq:supp_dehnen_conformal}
\end{equation}
At areal radius $R=rb_\gamma^2$, the spherical lapse $e^\Phi$ and mass $\mu$ follow from $1-2\mu/R=b_\gamma^{-4}(dR/dr)^2$ and $\partial_R\Phi=\mu/[R(R-2\mu)]$, with $\Phi(\infty)=0$. The spherical tangential pressures are $p_\theta=p_\phi=R\rho_\gamma\partial_R\Phi/2$.

We retain $b_\gamma$ in the rotating density and solve the stationary Einstein equations with the boundary conditions of Ref.~\cite{Fernandes2025}. We use Chebyshev collocation in a stretched coordinate based on $x=1-2r_H/r$ and expand in $\cos(2j\theta)$. In units of $r_H$, we prescribe $\chi$, $\Mh/\MBH$, and $a_0/\MBH$ and adjust $\mathcal M$ to obtain the required halo mass. If $\mathcal R(\mathbf z,\chi)$ is the residual of these equations and constraints, the stationary coefficients $\mathbf z_j$ at spin order $j$ satisfy
\begin{equation}
 (\partial_{\mathbf z}\mathcal R)_0\mathbf z_j
 =-[\chi^j]\mathcal R\!\left(\sum_{k<j}\mathbf z_k\chi^k,\chi\right).
 \label{eq:sm:stationary-series}
\end{equation}
We extract coefficients by Fourier projection on a small complex-spin circle. The field $r^2\varpi$ is odd in spin and the other stationary fields are even. We then use the horizon Smarr mass to set $\MBH=1$. For complex radial integration, we retain the spherical solution and continue the higher-order fields with rational functions whose poles lie on the negative real radial axis. We impose the endpoint values and derivatives from horizon regularity and asymptotic flatness, then recover the tangential pressures from stress conservation.

For $\Mh/\MBH=10$ and $\comp=0.1$, the fourth-order fields on independent stationary grids differ at the sampled real radii by at most $2.4\times10^{-8}$ for Hernquist and $7.0\times10^{-10}$ for cored Dehnen. For cored Dehnen, the largest residual of the mixed-index Einstein equations on the exterior contour is $4.3\times10^{-8}$. At $\chi=0.30$, the direct and fourth-order values of $\MBH\Omega_H$ differ by $1.98\times10^{-5}$ for Hernquist and $4.27\times10^{-5}$ for cored Dehnen.

\subsection{Matter response and harmonic projection}

We perturb the stress tensor in Eq.~\eqref{eq:stress}, implementing the Eulerian pressure closure $\delta p_r=c_r^2\delta\rho$ and $\delta p_\theta=\delta p_\phi=0$ in Regge--Wheeler gauge. We construct the radial and azimuthal unit covectors from the fluid velocity and the metric as follows.
\begin{align}
 Q_\mu&=(dr)_\mu+u^ru_\mu, & k_\mu&=Q_\mu/L_Q,\nonumber\\
 P_\mu&=(d\phi)_\mu+u^\phi u_\mu-k^\phi k_\mu,
 &\eta_\mu&=P_\mu/L_P,
 \label{eq:sm:frame}
\end{align}
where $L_X^2=g^{\alpha\beta}X_\alpha X_\beta$. Writing $h_{\mu\nu}=\delta g_{\mu\nu}$, we use $\delta u^\mu=v^\mu+\tfrac12 h_{\alpha\beta}u^\alpha u^\beta u^\mu$ with $v^t=0$. Both the projectors and the norms in Eq.~\eqref{eq:sm:frame} are varied. In particular, the stress variation includes $(p_\phi-p_\theta)\delta(\eta_\mu\eta_\nu)$ even though the tangential pressure variations vanish. We project $\delta G_{\mu\nu}=8\pi\delta T_{\mu\nu}$ and Eq.~\eqref{eq:conserve}, with the mixed stress variation $\delta T^\mu{}_{\nu}=g^{\mu\lambda}\delta T_{\lambda\nu}-h^{\mu\lambda}T_{\lambda\nu}$. The conservation projections make the fluid equations and constraints explicit in the radial reduction.

We use $e^{-i\omega t}Y_{\ell m}$ with $m=2$. Let $a,b$ index $t,r$ and $A,B$ index the unit sphere, with metric $\gamma_{AB}$, derivative $\mathcal D_A$, and volume form $\epsilon_{AB}$. For $X_A=-\epsilon_A{}^B\mathcal D_BY_{\ell m}$, the Regge--Wheeler amplitudes are
\begin{align}
 h_{ab}&=H_{ab}Y_{\ell m},& h_{AB}&=K\gamma_{AB}Y_{\ell m},
 &h_{aA}&=H_aX_A,\nonumber\\
 \delta\rho&=\rho_{1,\ell}Y_{\ell m},&v^r&=V_rY_{\ell m},
 &v^A&=V_{\rm e}\mathcal D^AY_{\ell m}+V_{\rm o}X^A.
 \label{eq:sm:harmonics}
\end{align}
We project onto conjugate scalar, vector, and tensor harmonics using Gauss--Legendre quadrature in $\cos\theta$. The tensor harmonics are $\mathcal D_A\mathcal D_BY_{\ell m}+\ell(\ell+1)\gamma_{AB}Y_{\ell m}/2$ and $\mathcal D_{(A} X_{B)}$. The scalar, gradient, and curl projections of stress conservation give three polar equations and one axial equation per multipole. For $\ell\ge2$, setting the two trace-free angular metric amplitudes to zero fixes the angular gauge functions. Setting the polar part of $h_{aA}$ to zero fixes the remaining two. This also fixes any analytic residual gauge transformation at its first nonzero spin order.

The axial-led sector contains the axial $\ell=2,4$ and polar $\ell=3$ multipoles. The parities are exchanged in the polar-led sector. Coupling multipoles separated by $|\Delta\ell|$ requires at least $|\Delta\ell|$ powers of spin, so coupling $\ell=2$ to $\ell\ge5$ and back first affects its frequency at sixth order or higher~\cite{Pani2012,Franchini2023}. Keeping $\ell=2,3,4$ suffices through fourth order and for the fifth-order check.

\subsection{Constrained radial system}

We use $y=r-r_H(\chi)$ and $s=\ln(y/y_0)$, introduce the first derivatives of $H_{tt}$, $K$, and $H_t$ as variables, and rescale the perturbations using the spherical solution. The projected equations take the form $\mathsf A U'+\mathsf B U=0$, where the prime denotes $d/ds$ and $U$ contains both evolution and constrained variables. We write $U=\mathsf T Y$ in terms of independent variables $Y$ that obey $Y'=\mathsf GY$. Substitution gives
\begin{equation}
 \mathsf A(\mathsf T'+\mathsf T\mathsf G)+\mathsf B\mathsf T=0.
 \label{eq:sm:reduction}
\end{equation}
The spherical rank fixes the number of independent variables. At each order we solve for $\mathsf T$ and $\mathsf G$ using the lower-order sources and check the remaining projected equations. In spherical symmetry the axial perturbations satisfy an independent master equation, $\partial_{R_*}^2\Psi+[\omega^2-V_{\rm ax}]\Psi=0$, where $dR_*/dR=[e^{2\Phi}(1-2\mu/R)]^{-1/2}$ and
\begin{equation}
 V_{\rm ax}=e^{2\Phi}\left[\frac{\ell(\ell+1)}{R^2}
                            -\frac{6\mu}{R^3}+4\pi\rho\right].
 \label{eq:sm:static-axial}
\end{equation}
The separate spherical polar reduction uses the same pressure closure and includes acoustic and gravitational waves~\cite{Cardoso2022,Speeney2024}.

\subsection{Radiative boundary conditions}
\label{sec:supp_radiation}

At the nonextremal horizon, $r_*\sim\kappa_H^{-1}\ln(y/y_0)$ and the frequency in the frame rotating with the horizon is $\widetilde\omega=\omega-m\Omega_H$. The ingoing gravitational wave has radial dependence $y^{-i\widetilde\omega/\kappa_H}$. For the acoustic wave, the homogeneous equations for the density perturbation $q=\delta\rho$ and the orthonormal radial momentum perturbation $P_r$ reduce to
\begin{equation}
 y\frac{d}{dy}\begin{pmatrix}q\\ P_r\end{pmatrix}
 =\begin{pmatrix}
 -(1+c_r^2)/c_r^2 & i\nu_H/c_r^2\\
 i\nu_H & -2
 \end{pmatrix}\begin{pmatrix}q\\ P_r\end{pmatrix},
 \quad \nu_H=\widetilde\omega/\kappa_H.
\end{equation}
The ingoing acoustic solution varies as $y^{p_s}$, with
\begin{equation}
 p_s=-\frac{1+3c_r^2}{2c_r^2}
      -\frac{i}{\kappa_Hc_r}\sqrt{\widetilde\omega-\omega_{\rm cut}}
                           \sqrt{\widetilde\omega+\omega_{\rm cut}},
 \qquad
 \omega_{\rm cut}=\frac{\kappa_H(1-c_r^2)}{2c_r}.
 \label{eq:supp_acoustic_indicial}
\end{equation}
We choose the root product that approaches $\widetilde\omega$ at high frequency in the upper half-plane and continue it to the quasinormal frequency. This selects one ingoing acoustic solution per polar multipole on the exterior side of the horizon. Smooth continuation of the effective fluid through the horizon is a separate question.

For the near-horizon system $dY/d\ln y=\mathsf GY$ with $\mathsf G=\sum_k\mathsf G_k y^k$, we initialize each ingoing solution as $y^p\sum_{q\ge0}b_q y^q$. Its coefficients obey $[(p+q)\mathsf I-\mathsf G_0]b_q=\sum_{k=1}^q\mathsf G_k b_{q-k}$. In compact halos we solve the stationary equations locally at each spin order and compare that solution with the continued exterior fields where their real radial intervals overlap. We extract coefficients on a small complex radial circle. For the plotted Dehnen models the maximum indicial residual is $9.2\times10^{-10}$. The independent angular projection residual and the fraction in negative powers of the regularized generator are at most $3.1\times10^{-6}$ and $6.0\times10^{-6}$.

At infinity the outgoing gravitational and acoustic waves have radial factors $e^{i\omega r_*}$ and $e^{i\omega r_*/c_r}$, respectively, with $r_*\sim r+2M_{\rm ADM}\ln(r/r_0)$. The outgoing acoustic density scales as $r^{-2}$ and $P_r/q\to c_r$. Beyond $y_b$ we follow the complex contour $y=y_b+\varsigma e^{i\alpha}$, with real $\varsigma\ge0$ and $\operatorname{Im}(\omega e^{i\alpha})>0$. Both outgoing waves then decay along the contour. At the outer endpoint we project onto the decaying solutions and continue that spectral subspace in spin. We repeat the matching with different outer radii, contour angles, turning radii $y_b$, and radial resolutions.

\subsection{Matching and frequency coefficients}
\label{sec:supp_matching}

We integrate from both ends to $y=2\MBH$ on logarithmic Chebyshev panels, normalizing each basis during propagation. There we write the two bases in blocks $(X_b,Y_b)$, with $b=H,\infty$, in a common chart with invertible $X_b$. The difference $\mathsf D=Y_HX_H^{-1}-Y_\infty X_\infty^{-1}$ has a null vector when both boundary conditions admit the same nonzero solution. Near the gravitational mode this gives the scalar matching condition
\begin{equation}
 F=\mathsf D_{00}-\mathsf D_{0s}\mathsf D_{ss}^{-1}\mathsf D_{s0}=0,
 \label{eq:supp_match}
\end{equation}
where $0$ denotes the component followed from the spherical gravitational mode and $s$ the complementary block, with $\mathsf D_{ss}$ invertible. Independent spherical and first-order calculations fix $\omega_0$ and $\omega_1$. For a simple root, the higher-order coefficients follow from
\begin{equation}
 \omega_j=-\frac{[\chi^j]F\bigl(\sum_{k<j}\omega_k\chi^k,\chi\bigr)}
                 {\partial_\omega F(\omega_0,0)},\qquad j\ge2.
 \label{eq:supp_frequency_series}
\end{equation}
We integrate each spin order and compute frequency derivatives by centered differences. Unless stated otherwise we use $\hat\omega^{[4]}=\sum_{j=0}^4\hat\omega_j\chi^j$. Both odd and even powers occur at fixed $m=2$, so the change from third to fourth order tests sensitivity to truncation. Independent grids and direct stationary solutions also check the equilibrium expansion. For the fifth-order test we extend the local horizon solution and keep the lower-order frequency coefficients fixed. The two radial methods in this test use the same projected equations, equilibrium, and radiative boundary conditions.

\section{Frequency benchmarks and numerical resolution}
\label{sec:supp_convergence}

For both profiles we check the spherical axial equations against Eq.~\eqref{eq:sm:static-axial} and the polar equations against an independent calculation in areal radius on the same equilibrium. At first order in spin we solve the angular-momentum constraint for the frame dragging, normalized to unit $J/\MBH^2$. Table~\ref{tab:supp_static_controls} gives the spherical poles and first spin derivatives. Changing the radial settings shifts the poles by at most $2.5\times10^{-13}$ and their derivatives by at most $8.6\times10^{-10}$. In vacuum the corresponding changes are $1.2\times10^{-13}$ and $2.1\times10^{-11}$.

\begin{table}[!htbp]
 \caption{Dimensionless spherical poles and first spin derivatives at $\Mh/\MBH=10$, $a_0/\MBH=100$, $c_r=0.9$, and $c_t=0$.}
 \label{tab:supp_static_controls}
 \begin{ruledtabular}
 \begin{tabular}{lccc}
 Halo & Branch $s$ & $\hat\omega_s(0)$ & $\partial_\chi\hat\omega_s(0)$ \\
 \hline
 Hernquist & A & $0.3097593627-0.0735727413i$ & $0.0863816943+0.0012757221i$ \\
 Hernquist & P & $0.3097135185-0.0735391720i$ & $0.0863549781+0.0012636640i$ \\
 Cored Dehnen & A & $0.3386129662-0.0806093278i$ & $0.1032836053+0.0016320590i$ \\
 Cored Dehnen & P & $0.3386090346-0.0806097958i$ & $0.1032864339+0.0016308523i$ \\
 \end{tabular}
 \end{ruledtabular}
\end{table}

We use the same spin order for the halo and Kerr poles. At $\chi=0.25$, the continued-fraction Kerr pole is $0.4105179098-0.0880476503i$ and its quartic approximation is $0.4104846276-0.0880523761i$. Their difference has modulus $3.36\times10^{-5}$, which exceeds the common Hernquist shift of about $9.2\times10^{-7}$ at $\comp=10^{-6}$. Inserting the Kerr polynomial in the projected axial vacuum equations gives a matching residual below $2.7\times10^{-10}$ per coefficient in frequency units. The unreduced polar vacuum equations give a relative angular backward residual below $1.5\times10^{-11}$. At $\chi=0.30$, the quartic Kerr relative errors in the oscillation frequency and damping rate are $2.1\times10^{-4}$ and $1.4\times10^{-4}$.

For the rotating halos we vary the near-horizon starting radius, radial panels, exterior contour, continuation of the background fields, and quadrature used to extract the spin coefficients. Two numerical settings $a,b$ at the same physical parameters give a change $V=|\dpar^{(a)}-\dpar^{(b)}|$. If $\delta a_j$ is the change in the coefficient of $\chi^j$ in $\dpar$, $E=\sum_j|\delta a_j||\chi|^j$ bounds $V$ for those settings without cancellations between orders. Table~\ref{tab:supp_split_resolution} compares $|\dpar|$ with these numerical changes and with the change from third to fourth order in spin. Both checks resolve the splitting for $\Mh/\MBH=10$ and $\comp=0.1$ in both profiles. At $\comp=10^{-3}$, refining the radial calculation for Hernquist gives $\dpar=(-3.77+4.03i)\times10^{-9}$, whose magnitude is comparable to $E=5.20\times10^{-9}$. The tabulated poles for the redshift scan use different radial settings from this refinement.

\begin{table}[!htbp]
 \caption{Numerical resolution of the complex splitting at $\chi=0.25$, $c_r=0.9$, and $c_t=0$. The radial column is $V$ for Hernquist and $E$ for cored Dehnen, with $E$ also used for the refined Hernquist model at $\comp=10^{-3}$. Bounds for compactness ranges summarize the tested points. The final column gives the modulus of the cubic-to-quartic change where recorded.}
 \label{tab:supp_split_resolution}
 \begin{ruledtabular}
 \begin{tabular}{lccccc}
 Halo & $\Mh/\MBH$ & $\comp$ & $|\dpar|$ & Radial variation & Spin-order change \\
 \hline
 Hernquist   & $10$   & $10^{-1}$ & $5.85\times10^{-5}$ & $2.89\times10^{-8}$ & $4.73\times10^{-8}$ \\
 Hernquist   & $10$   & $10^{-2}$ & $8.16\times10^{-7}$ & $2.40\times10^{-7}$ & $1.89\times10^{-7}$ \\
 Hernquist   & $10$   & $10^{-3}$ & $5.52\times10^{-9}$ & $5.20\times10^{-9}$ & -- \\
 Hernquist   & $10$   & $10^{-6}$--$10^{-4}$ & $\leq7.00\times10^{-9}$ & $\geq1.46\times10^{-7}$ & -- \\
 Cored Dehnen & $10$   & $10^{-1}$ & $3.24\times10^{-6}$ & $6.77\times10^{-8}$ & $5.78\times10^{-8}$ \\
 Cored Dehnen & $10$   & $10^{-6}$--$10^{-2}$ & $\leq2.32\times10^{-8}$ & $\geq9.02\times10^{-8}$ & $\geq9.14\times10^{-8}$ \\
 Cored Dehnen & $10^3$ & $10^{-1}$ & $2.52\times10^{-7}$ & $3.48\times10^{-6}$ & $3.01\times10^{-6}$ \\
 Cored Dehnen & $10^3$ & $10^{-3}$ & $8.11\times10^{-9}$ & $1.08\times10^{-7}$ & $8.72\times10^{-8}$ \\
 \end{tabular}
 \end{ruledtabular}
\end{table}

\subsection{Spin sequences}

\begin{figure}[!htbp]
 \centering
 \includegraphics[width=0.9\linewidth]{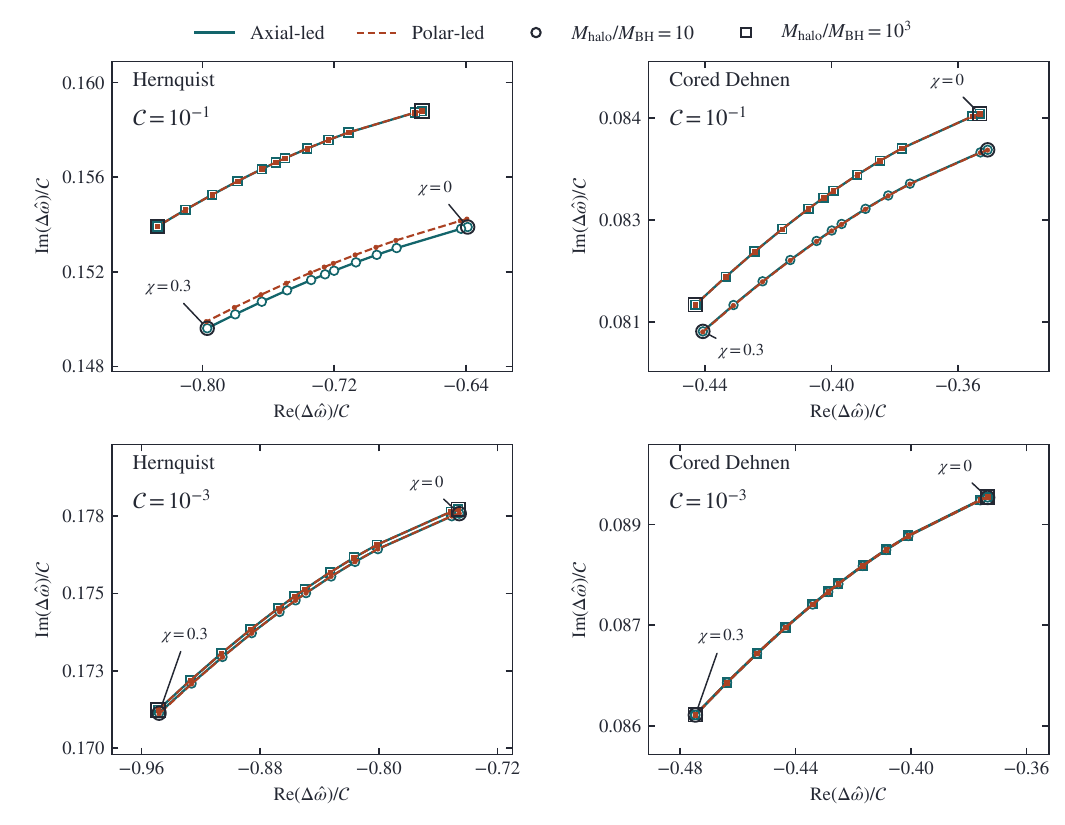}
 \caption{Complex frequency shifts for Fig.~\ref{fig:spin} after subtracting the fourth-order Kerr pole at the same spin and dividing by $\comp$. Columns show the profiles and rows show the compactnesses. Larger markers identify $\chi=0$ and $0.30$. The axis ranges differ between profiles.}
 \label{fig:spin_shift}
\end{figure}

For each profile we sample $\chi=0,0.01,0.10,0.125,0.15,0.175,0.185,0.20,0.225,0.25,0.275,0.30$ at $\comp=10^{-1},10^{-3}$ and $\Mh/\MBH=10,10^3$. Both profiles use representative stationary resolutions of $86\times6$ at $\comp=10^{-1}$, and $98\times6$ and $106\times6$ at $\comp=10^{-3}$ for $\Mh/\MBH=10$ and $10^3$, respectively. The largest individual pole variation is $7.11\times10^{-6}$, for the compact heavy cored Dehnen polar-led sequence. The largest relative cubic-to-quartic changes are $6.8\times10^{-4}$ in oscillation frequency and $3.8\times10^{-4}$ in damping rate. At $\comp=10^{-3}$ the two mass tracks nearly coincide within each profile in Fig.~\ref{fig:spin_shift}.

\subsection{Fixed-geometry sound-speed scan}
\label{sec:supp_sound}

We hold $\Mh/\MBH=10$, $a_0/\MBH=100$, $\chi=0.25$, and $c_t=0$ fixed. At each $c_r=0.4,0.5,\ldots,0.9$, we recompute the reduced equations and the ingoing and outgoing solution spaces. Before reduction, the operator coefficients are linear in $c_r^2$ plus a constant. At $c_r=0.6$ interpolation agrees with direct evaluation to within $5.8\times10^{-14}$ for Hernquist and $3.5\times10^{-15}$ for cored Dehnen at the tested points.

Lowering $c_r$ from $0.9$ to $0.4$ changes the complex splitting by $(5.75-1.16i)\times10^{-5}$ in Hernquist. For cored Dehnen the modulus of the corresponding complex change is $2.80\times10^{-6}$. The radial variations in these changes are $1.92\times10^{-8}$ and $2.63\times10^{-8}$, respectively. The changes from third to fourth order are $2.42\times10^{-7}$ and $2.01\times10^{-8}$. Over the same sound-speed interval the axial-led frequencies move by $1.15\times10^{-7}$ in Hernquist and $5.74\times10^{-9}$ in cored Dehnen. The latter shift lies within its radial variation. The cored Dehnen polar-led frequency moves by $2.81\times10^{-6}$.

\section{Independent cored Dehnen benchmark}
\label{sec:supp_independent_dehnen}

For both cored Dehnen halos at $\comp=0.1$, we compare shooting with a Chebyshev boundary-value calculation on the same equilibrium with the same radiative boundary conditions. At zero spin the axial Regge--Wheeler equation and an independently assembled set of polar Einstein--fluid equations reproduce the spherical splittings to within $3.2\times10^{-13}$. At finite spin we impose all but one continuity condition between radial intervals and use the remaining mismatch to determine the frequency. With the same spherical and linear-spin coefficients, the two methods give fourth-order splittings that agree within $7.2\times10^{-12}$ on matched grids. Changing the grids produces a larger variation, reported in Table~\ref{tab:supp_independent_dehnen}.

\begin{table}[!htbp]
 \caption{Independent cored Dehnen benchmark at $\comp=0.1$, $c_r=0.9$, and $c_t=0$. $V_p$ is the modulus of the difference in the splitting between radial settings at spin order $p$. The quintic calculation uses an independent local expansion of the horizon geometry on its first radial interval.}
 \label{tab:supp_independent_dehnen}
 \begin{ruledtabular}
 \begin{tabular}{cccccc}
 $\Mh/\MBH$ & $\dpar(0)$ & $\dpar^{[4]}(0.25)$ & $V_4$ & $\dpar^{[5]}(0.25)$ & $V_5$ \\
 \hline
 $10$ & $(-3.9316-0.4679i)\times10^{-6}$ & $(-3.1544-0.7237i)\times10^{-6}$ & $6.03\times10^{-8}$ & $(-3.1506-0.7293i)\times10^{-6}$ & $1.47\times10^{-7}$ \\
 $10^3$ & $(-4.1833-0.9822i)\times10^{-10}$ & $(-2.3416-0.9205i)\times10^{-7}$ & $2.95\times10^{-6}$ & $(-5.2107-1.4856i)\times10^{-7}$ & $2.46\times10^{-5}$ \\
 \end{tabular}
 \end{ruledtabular}
\end{table}

We extend the stationary solution and the near-horizon fit through fifth order while keeping the lower-order frequency coefficients fixed. For $\Mh/\MBH=10$, the local fit reduces the largest near-horizon propagation residual of the polar-led mode from $4.08\times10^{-3}$ to $3.05\times10^{-4}$. On this grid the two solvers agree on both frequencies within $1.3\times10^{-11}$. The fifth-order change in the splitting from $\chi=0$ to $0.25$ is $(7.81-2.61i)\times10^{-7}$, with a radial variation of $1.47\times10^{-7}$. For $\Mh/\MBH=10^3$ the splitting at $\chi=0.25$ is smaller than the radial variation at both orders.

To compare the profiles at the same horizon time factor $z$, we fix $\Mh/\MBH=10$ and $\chi=0.25$ and adjust the cored Dehnen scale. At $a_0/\MBH=51.48739$, the cored Dehnen value $z=0.90975327$ agrees with that of the Hernquist model at $a_0/\MBH=100$ within $2.46\times10^{-9}$. The cored Dehnen splitting has magnitude $2.02\times10^{-5}$, with paired radial variation $1.81\times10^{-8}$ and a change of $2.42\times10^{-8}$ from third to fourth order. Each horizon still sets its own local Kerr mass, spin, and angular shift.

\section{Common redshift and comparison with Kerr}
\label{sec:supp_redshift_approximants}

In the spherical seed let $e^{2\Phi}=-g_{tt}$, $B_{\rm sph}=1-2m_{\rm sph}(R)/R$, and $Z=e^\Phi/\sqrt{B_{\rm sph}}$, with $\Phi(\infty)=0$. The equation $\Phi'=m_{\rm sph}/[R(R-2m_{\rm sph})]$ for vanishing radial pressure gives $Z'/Z=m_{\rm sph}'/(R-2m_{\rm sph})$, where primes denote areal-radius derivatives. Thus the horizon time factor is
\begin{equation}
 z_0=\exp\!\left[-\int_{R_H}^{\infty}\frac{m_{\rm sph}'(R)}{R-2m_{\rm sph}(R)}\,dR\right].
 \label{eq:supp_spherical_lapse}
\end{equation}
We evaluate the same integral in the isotropic coordinate as $-\ln z_0=4\pi\int_{r_H}^\infty r F_\gamma/(b_\gamma+2r\partial_r b_\gamma)\,dr$, where $F_\gamma=b_\gamma^5\rho_\gamma$ and $R=rb_\gamma^2$. The seed is calibrated at the same $\MBH$, $\Mh$ and $a_0$ as the rotating configuration. Because $m_{\rm sph}'(R_H)=0$, the surface gravity is $z_0/(2R_H)$ and the spherical Smarr relation gives $\MBH=z_0 R_H/2$. The matching Schwarzschild mass is $M_L=R_H/2$. The time and mass conversions each supply one factor of $z_0$. Using $\chi_L\simeq z_0^2\chi$ gives the second of the two predictions tested in Fig.~\ref{fig:redshift},
\begin{equation}
 \hat\omega_{\rm fix}=z_0^2\wK(\chi),\qquad
 \hat\omega_{\rm res}=z_0^2\wK(z_0^2\chi).
\end{equation}
The Newtonian central potential gives $z_0=1-\comp/(2-\gamma)+o(\comp)$. Expanding the rescaled-spin expression yields Eq.~\eqref{eq:redshift_slope}. Both spherical predictions omit the spin dependence of the lapse and the angular shift in Eq.~\eqref{eq:reference}. For the locally nonrotating fluid at linear order in spin, the angular-momentum constraint gives $\Omega_e=6J\int_{R_H}^{\infty}(Z-z_0)R^{-4}\,dR$. The constant part of the near-hole redshift drops out of this integral.

The right panel of Fig.~\ref{fig:redshift} measures the error of each approximation relative to the halo-induced shift. For branch $s$ it is $|\hat\omega_{\rm app}-\hat\omega_s|/|\hat\omega_s-\wK(\chi)|$. We evaluate Kerr through fourth order in spin throughout. At each spin, the figure shows the largest ratio over the two branches and two halo masses for each profile. We use points recovered from the vector curves in Fig.~\ref{fig:spin_shift}. For $\Mh/\MBH=10$, $\comp=0.1$, and $\chi=0.25$, the recovered shifts agree with the tabulated frequencies after Kerr subtraction within $9\times10^{-10}$ for both branches of both profiles. At $\comp=0.1$, rescaling the spin gives maximum errors of $0.45\%$ (Hernquist) and $0.16\%$ (cored Dehnen) across the sampled spins, compared with $9.5\%$ and $10.5\%$, respectively, at fixed spin.

In the compactness scan at $\chi=0.25$ and $\Mh/\MBH=10$, varying the numerical settings changes the cored Dehnen shift by at most $3.4\%$ of its magnitude for $\comp\geq10^{-5}$. At $\comp=10^{-6}$ the polar-led variation reaches $34\%$ of the shift.

We fit $1-\hat\omega_s/\wK=c_s\comp$ at $\chi=0.25$, fixing the zero-compactness frequency to Kerr. The complex least-squares slope is $c_s=\sum_j\comp_j(1-\hat\omega_{s,j}/\wK)/\sum_j\comp_j^2$. For $\comp\leq10^{-4}$ the Hernquist slopes are $2.199331+0.049769i$ (axial-led) and $2.199349+0.049907i$ (polar-led). For cored Dehnen they are $1.099860+0.024904i$ and $1.099486+0.024525i$, respectively. Applying the fit weights and the triangle inequality to the paired radial variations of the splitting bounds the variation of the slope difference by $4.1\times10^{-3}$ for Hernquist and $3.72\times10^{-3}$ for cored Dehnen. The measured slope differences, $1.4\times10^{-4}$ and $5.32\times10^{-4}$ in magnitude, lie within those bounds.

\end{document}